# Interplay of Oxygen Incorporation and Crystalline Coherence in Governing the Magnetic, Electronic and Thermoelectric Properties of Epitaxial $LaCoO_3$ Thin Films

Tongwei Zhu,[a] Brajagopal Das,[b] Amit Cohen,[b] Régis Debord,[c] Nadia Baskali Bouregaa,[d] Anne Lamirand,[a] Claude Botella,[a] Clarisse Furgeaud,[a] Guillaume Saint-Girons,[a] Stéphane Pailhès,[c] Lior Kornblum,[b] and Romain Bachelet[a]*

a. *Institut des Nanotechnologies de Lyon - INL, UMR5270, CNRS, Université Claude Bernard Lyon 1, INSA, CPE Lyon, Ecole Centrale de Lyon, 69134 Ecully, France. *E-mail : romain.bachelet@ec-lyon.fr*

b. *Andrew and Erna Viterbi Faculty of Electrical and Computer Engineering, Technion Israel Institute of Technology, Haifa 32000-03, Israel.*

c. *Institut Lumière Matière – ILM, UMR5306, CNRS, Université Claude Bernard Lyon 1, 69622 Villeurbanne, France.*

d. *Institut des Sciences Analytiques – ISA, UMR5280, CNRS, Université Claude Bernard Lyon 1, 69100 Villeurbanne, France.*

## Abstract

Multifunctionality in epitaxial $LaCoO_3$ thin films arises from the coupling between lattice distortion, spin-state balance, and charge transport. Here, a constant cation stoichiometry is maintained while the oxidizing strength is tuned through oxygen partial pressure and radio-frequency (RF) plasma activation during molecular beam epitaxy. Increased oxygen incorporation contracts the out-of-plane lattice, strengthens ferromagnetism up to a saturation magnetization of ≈1.1 µB/u.c., and simultaneously reduces the room-temperature resistivity by more than one order of magnitude (approximately 25-fold). Pairwise comparisons further reveal complementary roles of oxygen incorporation and crystalline coherence: oxygen-deficiency-induced lattice expansion is accompanied by weakened ferromagnetism and increased resistivity, whereas once the average lattice state becomes essentially unchanged, reduced crystalline coherence further suppresses the magnetic response and hinders charge transport, consistent with increased domain-wall pinning and carrier scattering. This work identifies oxygen incorporation and crystalline coherence as complementary degrees of freedom for tuning the structural, magnetic, and electronic properties of epitaxial $LaCoO_3$ thin films.

## Keywords

# Introduction

$LaCoO_3$ (LCO)–based perovskite cobaltites have attracted significant technological interest owing to their multifunctional behavior, combining tunable electronic and magnetic responses with mixed ionic–electronic transport.[1,2,3] These attributes have positioned LCO thin films as promising materials for applications in solid-oxide fuel cell cathodes,[4] oxide-based spintronics,[5] and catalysis.[6] The functionalities of LCO films are governed by a delicate interplay among lattice structure, epitaxial strain, and—critically—oxygen stoichiometry, which directly controls lattice volume, Co valence, and the balance of competing spin states.[7,8,9] Consequently, even subtle changes in oxygen incorporation or crystalline quality can produce pronounced variations in magnetic ordering and electronic transport. A detailed understanding of how these factors interact is therefore essential for the rational design of multifunctional LCO thin films.

Epitaxial LCO thin films can stabilize a robust ferromagnetic phase with a Curie temperature near 85 K, whereas bulk LCO is predominantly non-ferromagnetic in its ground state.[10] Tensile strain is widely regarded as an important prerequisite for this emergent thin-film ferromagnetism through tetragonal distortion and spin–orbital reconstruction.[11,12] In bulk LCO, however, Yan *et al.* identified a weaker ferromagnetic contribution associated with surface regions, where reduced coordination was proposed to stabilize the intermediate-spin state and promote ferromagnetic exchange.[13] By contrast, thickness-dependent study on epitaxial films indicates that their strain-stabilized ferromagnetism is predominantly a volume property, with the magnetic moment becoming strongly suppressed only in the ultrathin limit where surface effects become significant.[14] The role of oxygen incorporation remains less clear: vacancy-related structures have been proposed to cooperate with strain and enhance ferromagnetism,[15,16] whereas other studies report the strongest response near stoichiometry and its suppression with increasing oxygen deficiency or $Co^{2+}$ content.[17] In practice, oxygen incorporation often evolves simultaneously with cation composition, strain relaxation, and crystalline coherence, making it difficult to distinguish their respective contributions to the magnetic properties.

Similar uncertainties arise in charge transport. Bulk LCO is commonly described as a self-doped *p*-type semiconductor with a Seebeck coefficient of approximately 600 $\mu V \cdot K^{-1}$ and a resistivity of about 10 $\Omega \cdot cm$.[8,18] Epitaxial LCO films are generally much more resistive because oxygen vacancies compensate intrinsic holes, while strain, Co valence, defects, interfaces, and crystalline coherence may further influence carrier localization and hopping. Liu *et al*. reported resistivities ranging from $10^4$ to $10^2$ $\Omega \cdot cm$ between 100 and 300 K for LCO films grown on $SrTiO_3$ (STO) at 375 mTorr.[2] Biswas *et al*. further demonstrated reversible oxygen-vacancy-driven changes in conductivity; however, the accompanying evolution of crystallinity in their polycrystalline system makes it difficult to isolate the intrinsic role of oxygen incorporation.[19] A clearer understanding therefore requires distinguishing the influence of oxygen incorporation from that of crystalline coherence under comparable epitaxial conditions.

Here, molecular beam epitaxy (MBE) is employed to systematically tune the oxidizing strength through oxygen partial pressure and radio-frequency (RF) plasma power in LCO films while maintaining the same STO(001) substrate, nominal thickness, growth temperature, and La/Co flux ratio. Because the effective oxidizing strength associated with a given RF plasma power depends on the specific MBE configuration, the present study aims to identify physically meaningful trends rather than to establish a universally transferable optimum plasma power. By combining structural characterizations with magnetic and transport measurements, we distinguish the complementary roles of oxygen incorporation and crystalline coherence.

# Experimental

## Growth of $LaCoO_3$ thin films

Approximately 30 nm-thick LCO films were epitaxially grown by solid-source oxide MBE, equipped with an RF oxygen-plasma cell, in an ultrahigh-vacuum chamber (base pressure $< 1 \times 10^{-9}$ Torr) on (001)-oriented $SrTiO_3$ substrates (from SurfaceNet GmbH). Before deposition, substrates were cleaned under ultraviolet light at 200 °C for 30 min to remove surface contaminants and then heated in the growth chamber to 700 °C under the different oxidizing growth conditions. La and Co were co-evaporated from effusion cells with fluxes calibrated in-situ by a quartz-crystal microbalance (QCM), resulting in a growth rate of ~1 nm $min^{-1}$. Four oxidation conditions (*oxygen partial pressure* $P(O_2)$ and oxygen plasma power) were compared with four separate samples, labelled as follows: *LCO_poly* ($P(O_2) = 1 \times 10^{-6}$ Torr, plasma off), *LCO_0* ($P(O_2) = 1 \times 10^{-5}$ Torr, plasma off), *LCO_200* ($P(O_2) = 1 \times 10^{-5}$ Torr, 200 W plasma power) and *LCO_400* ($P(O_2) = 1 \times 10^{-5}$ Torr, 400 W plasma power). After growth, the film was cooled to 20 °C under the same oxidization condition as growth with a cooling rate of 40 $°C \cdot min^{-1}$.

The growth quality was monitored in real-time by reflection high-energy electron diffraction (RHEED).

### Thin film characterization

Film thickness and crystal quality were determined by X-ray reflectivity (XRR) and X-ray diffraction (XRD) using a Rigaku SmartLab diffractometer equipped with a high-brilliance copper rotating-anode source (9 kW) and a two-bounce Ge(220) monochromator (Cu $k_{\alpha 1}$, $\lambda$ = 1.5406 Å). Surface morphology was examined by atomic force microscopy (AFM) in tapping mode. Chemical states were probed by X-ray photoelectron spectroscopy (XPS) using Al Kα radiation (1486.6 eV). Magnetic characterization was performed with a superconducting quantum interference device (SQUID) magnetometer integrated into a Magnetic Property Measurement System (MPMS3, Quantum Design). The resistivity measurements were conducted on perovskite samples (LCO_0, LCO_200 and LCO_400) by a home-made setup in the 300-350 K temperature range. Electrical resistivity was measured using a home-built apparatus originally designed for highly resistive bulk materials[20] and adapted here for highly resistive thin films. The in-plane resistance was determined by applying a voltage across the film surface and measuring the resulting current. To establish ohmic contact between the electrodes and the thin-film surface, the applied mechanical load was progressively increased while monitoring the current–voltage characteristics. A linear I–V response was obtained under a load of 11 kg, confirming ohmic contact. This load was subsequently maintained constant throughout the temperature-dependent measurements to preserve identical electrode–film contact conditions over the entire temperature range. The apparatus incorporates a Peltier-based temperature-control system, enabling measurements between 20 and 100 °C under ambient atmospheric conditions. With a current sensitivity down to approximately $10^{-12}$ A, the setup can measure resistivities up to approximately $10^5$ Ω·cm for a 35 nm-thick film at an applied voltage of 0.02 V. This dedicated high-resistance setup was required because conventional low-temperature DC transport systems, such as the Physical Property Measurement System (PPMS) available in our laboratory, cannot reliably measure films with such high resistivities. The PPMS is limited by a compliance voltage of approximately 0.5–1 V and a minimum accessible current of approximately 10 nA, corresponding to a maximum measurable resistance of only approximately 50–100 MΩ. In the van der Pauw configuration, this gives a maximum sheet resistance of approximately 230–460 MΩ $sq^{-1}$, equivalent to a resistivity of approximately 690–1380 Ω·cm for a 30 nm-thick film. This range is substantially below the measured resistivities of the present films, which range from approximately $10^3$ to $10^5$ Ω·cm. Consequently, reliable low-temperature resistivity and Hall-effect measurements could not be performed using the available PPMS. The substrate resistivity was measured to be above $10^{12}$ Ω·cm which is 6 orders of magnitude higher than the film indicating negligible contribution from substrate side.

## Results and discussion

### Structural properties

**LCO_poly**: 1 x $10^{-6}$ Torr, 0 W

**LCO_0**: 1 x $10^{-5}$ Torr, 0 W

**LCO_200**: 1 x $10^{-5}$ Torr, 200 W

**LCO_400**: 1 x $10^{-5}$ Torr, 400 W

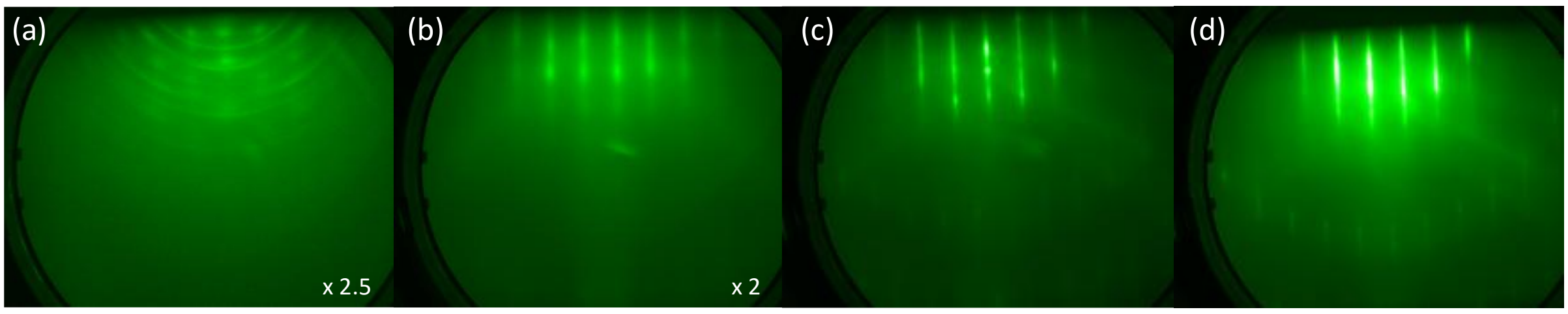

**Fig. 1 RHEED patterns** acquired along the azimuth [100] at 20 °C and 1 × $10^{-8}$ Torr, grown under four oxidation conditions: (a) LCO_poly: $P(O_2)$ = 1 × $10^{-6}$ Torr, without RF plasma power. The intensity of the image was amplified by a factor of 2.5 for clarity. (b) LCO_0: $P(O_2)$ = 1 × $10^{-5}$ Torr, without RF plasma power. The image intensity was amplified by a factor of 2 for clarity. (c) LCO_200: $P(O_2)$ = 1 × $10^{-5}$ Torr, RF plasma power = 200 W. The intensity was kept unchanged. (d) LCO_400: $P(O_2)$ = 1 × $10^{-5}$ Torr, RF plasma power = 400 W. The intensity was kept unchanged.

The RHEED pattern in Fig. 1 (a) exhibits a mixture of spot-like features and weak rings, indicating the coexistence of three-dimensional (3D) crystalline domains and randomly oriented crystallites at $P(O_2)$ = $10^{-6}$ Torr. Upon increasing the oxygen partial pressure to $10^{-5}$ Torr (Fig. 1 (b)), streaks emerge, consistent with two-dimensional (2D) growth; the lattice appears epitaxial, and the surface appears rather smooth, although of low intensity indicating a low crystalline quality. Fig. 1 (c) shows the pattern of the first plasma-assisted sample (LCO_200) with 200 W at $10^{-5}$ Torr. Here, the RHEED streaks become narrower and well contrasted; the appearance of the second Laue circle suggests an atomically abrupt surface with high crystalline quality. Finally, increasing the plasma power to 400 W (Fig. 1 (d)) yields more intense, well-defined streaks, clear second Laue circle, indicative of improved surface crystalline ordering and atomically-flat surface.

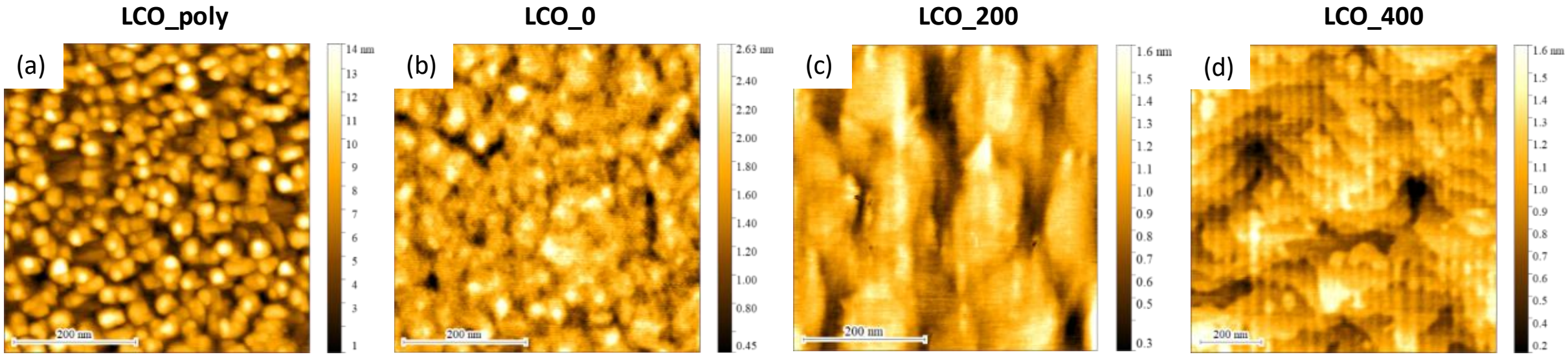

**Fig. 2 AFM topographic images** as a function of oxygen pressure and plasma power. (a) LCO_poly with image size $500 \times 500$ nm. The root-mean-square (RMS) roughness is 23.9 Å. (b) LCO_0 with image size $500 \times 500$ nm. The RMS roughness is 3.31 Å. (c) LCO_200 with image size $500 \times 500$ nm. The RMS roughness is 3.05 Å. (d) LCO_400 with image size $1 \times 1$ μm. The RMS roughness is 1.74 Å.

Fig. 2 presents tapping-mode AFM surface morphologies of all samples after plane-flattening to remove background curvature. At $P(O_2) = 1 \times 10^{-6}$ Torr without plasma, the LCO_poly film (Fig. 2 (a)) shows a rough, granular surface with irregular grains and a root-mean-square (RMS) roughness of 2.39 nm, consistent with the RHEED signature (Fig. 1 (a)) and XRR (Fig. S2), indicative of 3D polycrystalline growth. Increasing the oxygen pressure to $1 \times 10^{-5}$ Torr yields a much more uniform and smoother surface for LCO_0 (Fig. 2 (b)), with RMS = 3.3 Å; while AFM alone does not prove improved crystalline order, this smoothing correlates with the appearance of streaky RHEED features. Introducing oxygen plasma at 200 W under $1 \times 10^{-5}$ Torr further improves the morphology (LCO_200, Fig. 2 (c)), giving an RMS of 3.1 Å—on the order of a single atomic layer—suggesting near-conformal coverage across substrate steps. At 400 W (LCO_400, Fig. 2 (d)), well-resolved single-monolayer steps run diagonally across the scan and the RMS drops to 1.7 Å, consistent with the sharp, streaky RHEED pattern, confirming an atomically smooth surface.

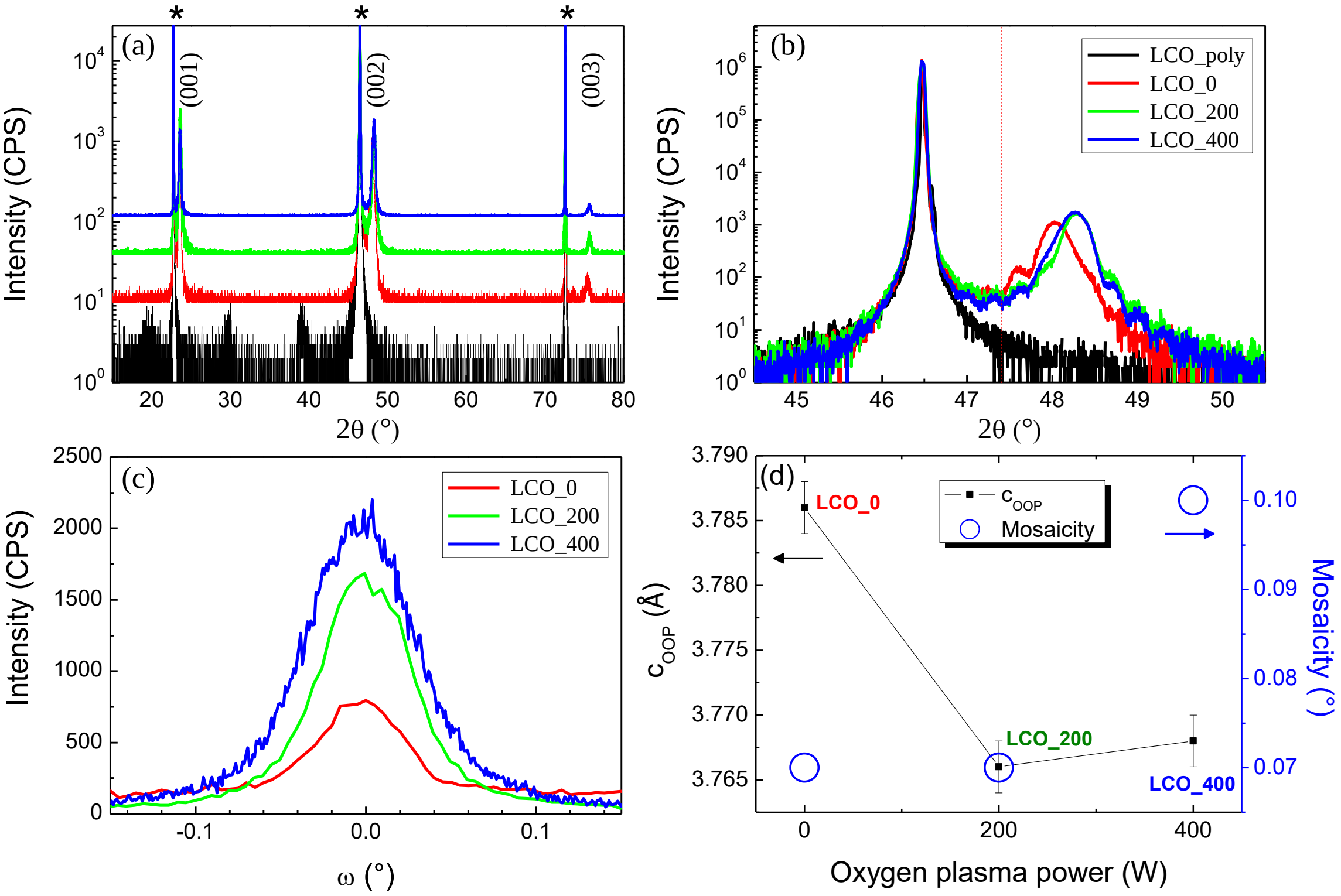

**Fig. 3 Structural characterizations by XRD** of LCO films grown under different oxidations. Black: LCO_poly, Red: LCO_0, Green: LCO_200, Blue: LCO_400. (a) Wide 2θ/ω scans from 15° to 80°. The asterisks (*) indicate the substrate peaks. (b) Expanded view of the (002) reflections. (c) ω-scans around (002) reflection for all perovskite LCO films. The mosaicity (full width at half maximum, FWHM) for LCO_0, LCO_200, LCO_400 are 0.07°, 0.07°, 0.10°, respectively. (d) Out-of-plane (OOP) lattice parameter and mosaicity for all perovskite samples, extracted from (002) reflection (b-c), plotted versus oxygen plasma power. The measuring error was estimated to be ± 0.002 Å.

To assess the crystalline properties, XRD was performed on all films. Fig. 3 (a) shows a wide 2θ/ω scan from 15° to 80°: every sample except LCO_poly (black trace) exhibits the characteristic perovskite phase with a single (001) orientation. A closer view of the (002) reflection in Fig. 3 (b) reveals that plasma assisted samples (LCO_200 and LCO_400) have globally shifted toward higher 2θ indicating a contraction of the out-of-plane lattice parameter compared to the sample without plasma assistance (LCO_0). The rocking curves around the (002) reflection are shown in Fig. 3(c). LCO_0 and LCO_200 exhibit the smallest full width at half maximum (FWHM) of 0.07°, indicating the lowest mosaic spread and highest epitaxial coherence, whereas LCO_400 shows a broader FWHM of 0.10°, corresponding to an approximately 40% higher mosaicity despite their nearly identical out-of-plane lattice parameter ($c_{OOP}$) values (same 2θ position in Fig. 3b). The larger mosaic spread of LCO_400 reflects a broader distribution of crystallographic orientations and reduced long-range lattice coherence, which may influence carrier scattering and magnetic-domain behavior. In contrast, LCO_0 and LCO_200 display identical low mosaicity but markedly different $c_{OOP}$ (different 2θ position in Fig. 3b).

Fig. 3 (d) further quantifies $c_{OOP}$, which follows the trend LCO_200 (3.766 Å) ≈ LCO_400 (3.768 Å) << LCO_0 (3.786 Å). Although LCO_200 exhibits the smallest nominal $c_{OOP}$ value, the difference between LCO_200 and LCO_400 falls within the experimental resolution (± 0.002 Å) and is therefore not considered significant. The observed trend is consistent with vacancy-driven chemical expansion, where oxygen deficiency is expected to enlarge the lattice cell by electrostatic repulsion effects from the cations without oxygen anion in-between. Under the epitaxial constraint imposed by the substrate, this expansion is mainly accommodated along the out-of-plane direction.[21–25] The noticeably larger $c_{OOP}$ of LCO_0 therefore suggests a higher degree of oxygen deficiency than in the plasma-assisted samples. In contrast, the nearly identical $c_{OOP}$ of LCO_200 and LCO_400, within the experimental resolution, does not allow a clear distinction of their oxygen contents based on XRD alone. Conventional methods for quantitatively determining oxygen stoichiometry are difficult to implement for these thin films because of their limited material volume. However, the lattice expansion of LCO_0 should be distinguished from crystalline mosaicity and is more consistent with a different oxygen-vacancy defect-related chemical state. Overall, these results show that the average lattice parameter and crystallographic coherence represent distinct structural characteristics that should both be considered when interpreting the magnetic and transport properties.

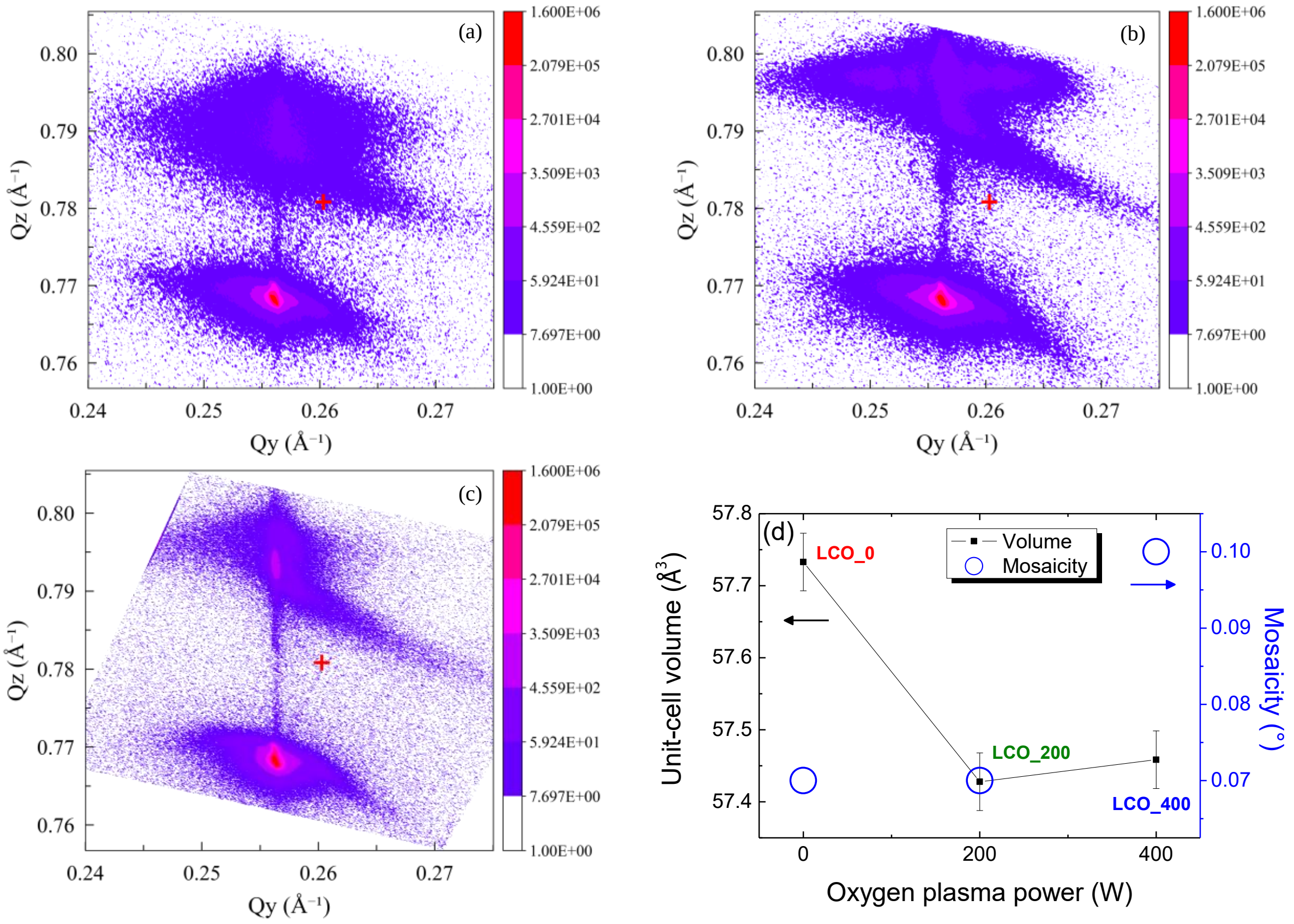

**Fig. 4 Reciprocal space maps** (RSM) measured by XRD around asymmetric (103) reflection of perovskite LCO films: (a) LCO_0, (b) LCO_200 and (c) LCO_400. Each map was plotted in reciprocal-space coordinates ($Q_y$ and $Q_z$) and the red cross marks the ideal fully relaxed perovskite reference point taking $a = b = c$ = 3.83 Å. (d) Unit-cell volume and mosaicity plotted versus oxygen plasma power. The error on the unit-cell volume was estimated to be 0.04 $Å^3$.

To assess the in-plane strain state, reciprocal space maps (RSMs) were acquired around the asymmetric (103) reflection for all perovskite epitaxial films. In each map, the main Bragg peak (103) of the film and the corresponding substrate peak are vertically aligned in reciprocal space ($Qy$), *i.e.*, the films and the substrate have the same in-plane lattice parameter ($a$ = 3.905 Å). Tilt towards fully relaxed position (red cross) indicates that although the films are predominantly strained on the substrate, slight relaxation is present at this thickness (30 nm). As the plasma power rises, the film peak intensity grows, indicating improved crystalline quality, in agreement with the results presented in Fig. 3. Fig. 4 (d) shows the unit-cell volume together with the mosaicity, where 200 W sample (LCO_200) exhibits the smallest value of 57.43 $Å^3$, consistent with its maximum out-of-plane contraction, and similar to that of the 400 W sample (LCO_400) within the resolution limit. LCO_0 exhibits the largest unit-cell volume, while presenting low mosaicity. As already mentioned, although the unit-cell volume of LCO_200 and LCO_400 are similar, their mosaicity differs by ~40%.

## Chemical state analysis

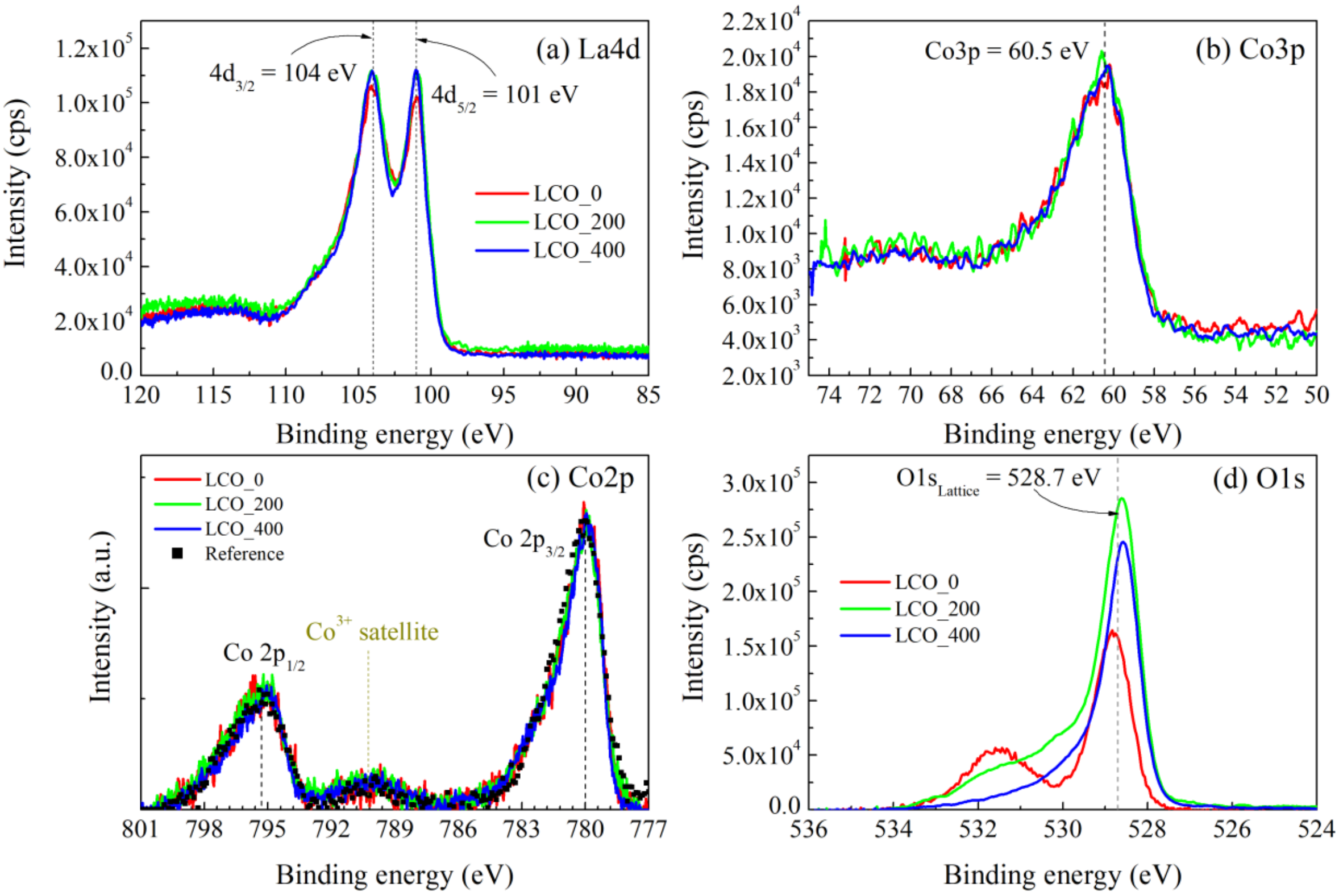

**Fig. 5 XPS core-level spectra** of the perovskite LCO films: LCO_0 (red), LCO_200 (green) and LCO_400 (blue). (a) La 4d core level with peak area normalized to that of LCO_400 and peak positions of all samples were aligned to La $4d_{5/2}$ = 101 eV for comparison with literature;[26] (b) Co 3p core level; (c) Co 2p core level of perovskite films with a reference spectrum,[26] presented in black dots where a Shirley background was removed. All peak intensities were normalized for comparison; and (d) O 1s core level.

XPS was employed to probe the chemical state of the perovskite films. To facilitate comparison with the literature reference,[26] the La $4d_{5/2}$ peak position was aligned to 101 eV, and the La 4d peak area of each sample was normalized to that of LCO_400 (Fig. 5 (a)). The same sample-specific scaling factor derived from this La 4d normalization was simultaneously applied to the other core-level spectra of the corresponding sample, without imposing any independent area matching on them. Thus, the comparable areas observed for Co 3p (Fig. 5 (b)) indicate that the La/Co cation ratio remains constant within the sensitivity and probing depth of XPS.

As the most relevant and sensitive XPS signal for probing electronic and magnetic state of cobalt, Co 2p was displayed in Fig. 5 (c). A Shirley background was removed and XPS reference spectrum of a bulk LCO[26] was added for comparison. In addition, for Co 2p spectra, the experimental spectra and the literature reference[26] were directly area-normalized to facilitate visual comparison. It can be seen that all samples have nearly identical line shape while the cobalt is predominantly in $Co^{3+}$ state since no $Co^{2+}$ satellite is observed as shown by Cabrera-German et *al*.[27] This does not eliminate the possibility of variations in oxygen stoichiometry across the samples. Importantly, although a deconvolution analysis of O 1s spectra in Fig. 5 (d) is done (Fig. S4) to separate bulk lattice oxygen contribution, it is worth noticing that quantification of such oxygen variation can be under capacity of XPS due to sensitivity factor variations, uncertainty of surface state, difference of crystallinity, roughness, etc. These subtle variations in oxygen stoichiometry are more sensitively captured by the differences in magnetic and transport properties, as discussed below.

## Magnetic properties

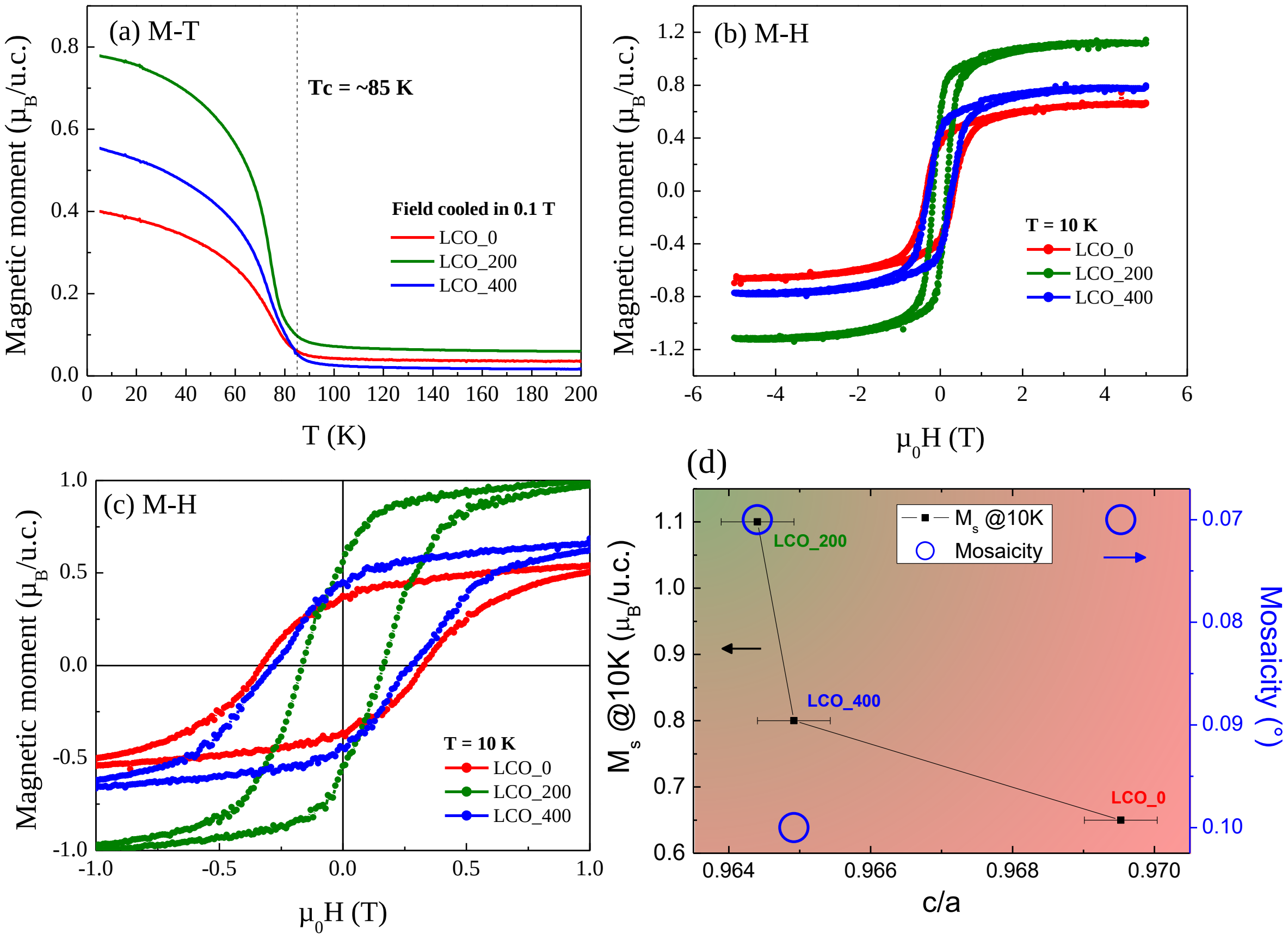

**Fig. 6 Magnetic characterizations** of the perovskite LCO films. (a) Temperature-dependent magnetization (*M–T*), and (b-c) Magnetic-field dependent magnetization (*M-H*) measured at 10 K of the LCO films, with (c) presenting an enlarged view around zero magnetic field to compare the coercive fields. LCO_0 exhibits the highest coercive field, LCO_200 the lowest, and LCO_400 an intermediate value. For the *M-T* measurements, the samples were field cooled in 0.1 T, and the data were collected during warming. Curie temperature ($T_c$) for LCO is generally reported to be around 85 K which is represented by dashed line in (a).[28] For the *M-H* loops, the samples were zero-field cooled to 10 K, after which the hysteresis loops were measured by sweeping magnetic field from +5 T to -5 T and then back to +5 T. In all these magnetization measurements, the magnetic field was applied parallel to the film surface (in-plane). (d) Saturation magnetization ($M_s$) at 10 K of the perovskite LCO films plotted versus their c/a ratio, with the mention of their mosaicity.

The magnetic characterizations of the LCO films (Fig. 6 and Fig. S5) indicate that all the films grown at $P(O_2) = 10^{-5}$ Torr exhibit ferromagnetic (FM) behavior (Fig. 6 (a-c)) with expected paramagnetic-to-ferromagnetic transition near 85 K, consistent with the previous studies.[10,28] In contrast, the film grown at an oxygen partial pressure reduced by an order of magnitude ($10^{-6}$ Torr) does not show such a transition (Fig. S5), highlighting the critical importance of oxygen partial pressure during growth. Among the films grown at $10^{-5}$ Torr, LCO_200 exhibits the strongest FM behavior, reaching a saturation magnetization ($M_s$) of ~1.1 μB/u.c. (Fig. 6 (b)), closely matching previously reported values for the LCO films under identical strain conditions.[1] In contrast, LCO_0 and LCO_400 display much weaker saturation magnetizations (~0.65 μB/u.c. and ~0.8 μB/u.c., respectively). Similarly, LCO_200 exhibits the lowest coercive field (~1960 Oe), followed by LCO_400 (~2925 Oe), while LCO_0 shows the highest coercivity among the three samples (Fig. 6 (c)).

As mentioned before, LCO_0 film grown without atomic oxygen suffers from oxygen-vacancy related lattice expansion. Oxygen vacancies in the lattice decrease the magnetic moment by suppressing the super-exchange mechanism.[7,8,9] In contrast, LCO_200 film grown with atomic oxygen gets a more compact lattice without oxygen vacancies, or much lower than LCO_0, explaining the much higher magnetic moment than LCO_0. However, the LCO_400 film grown with atomic oxygen as well as the LCO_200, its magnetic moment is much weaker (by ~30%) although their oxygen-related lattice parameters are very similar. Our structural characterization points to crystalline coherence as an additional important structural parameter. Although LCO_200 and LCO_400 exhibit essentially identical average lattice parameters within the experimental uncertainty, the rocking-curve FWHM increases from 0.07° to 0.10°, corresponding to an approximately 40% increase in mosaic spread. Such an increase reflects a broader distribution of crystallographic orientations and reduced long-range epitaxial coherence. The associated local lattice tilts and low-angle boundaries may weaken the coherence of the ferromagnetic exchange network while simultaneously providing additional pinning centers for magnetic domain walls, providing a plausible explanation for the reduced saturation magnetization and increased coercive field of LCO_400. Conversely, LCO_0 and LCO_200 exhibit comparable rocking-curve FWHM values but markedly different $c_{OOP}$ and magnetic properties, with LCO_0 displaying a substantially lower saturation magnetization (by ~40%) and a higher coercive field. This comparison indicates that similar crystalline coherence alone is insufficient to produce comparable magnetic behavior, highlighting the important role of oxygen-related lattice expansion in the overall magnetic properties. Taken together, these two comparisons suggest that oxygen incorporation primarily governs the average lattice state and establishes the overall magnetic response, whereas crystalline coherence, reflected by the mosaicity, provides an additional degree of freedom that becomes particularly important once the average lattice state remains essentially unchanged, as in the case of LCO_200 and LCO_400.

An alternative explanation concerns the possible role of surface-related ferromagnetism. Yan *et al.* proposed that the ferromagnetic component in bulk LCO originates predominantly from surface regions, where the reduced coordination stabilizes the intermediate-spin state, and further demonstrated that the coercive field increases with increasing surface-to-volume ratio in crushed single crystals.[13] Their interpretation provides an important framework for understanding ferromagnetism in bulk LCO. However, epitaxial thin films introduce an additional degree of freedom through substrate-induced strain, and recent thickness-dependent study has shown that strained epitaxial LCO films exhibit predominantly volume ferromagnetism, with the magnetic moment being strongly suppressed only in the ultrathin limit where surface effects become dominant.[14] Therefore, although surface-related effects may still contribute, they are unlikely to dominate the magnetic behavior of the present ~30 nm thick films. Consistent with this picture, no clear correlation is observed in our samples between the AFM-derived surface morphology (or specific surface) and the measured saturation magnetization, suggesting that surface morphology alone cannot account for the magnetic differences between LCO_200 and LCO_400.

## Electrical transport

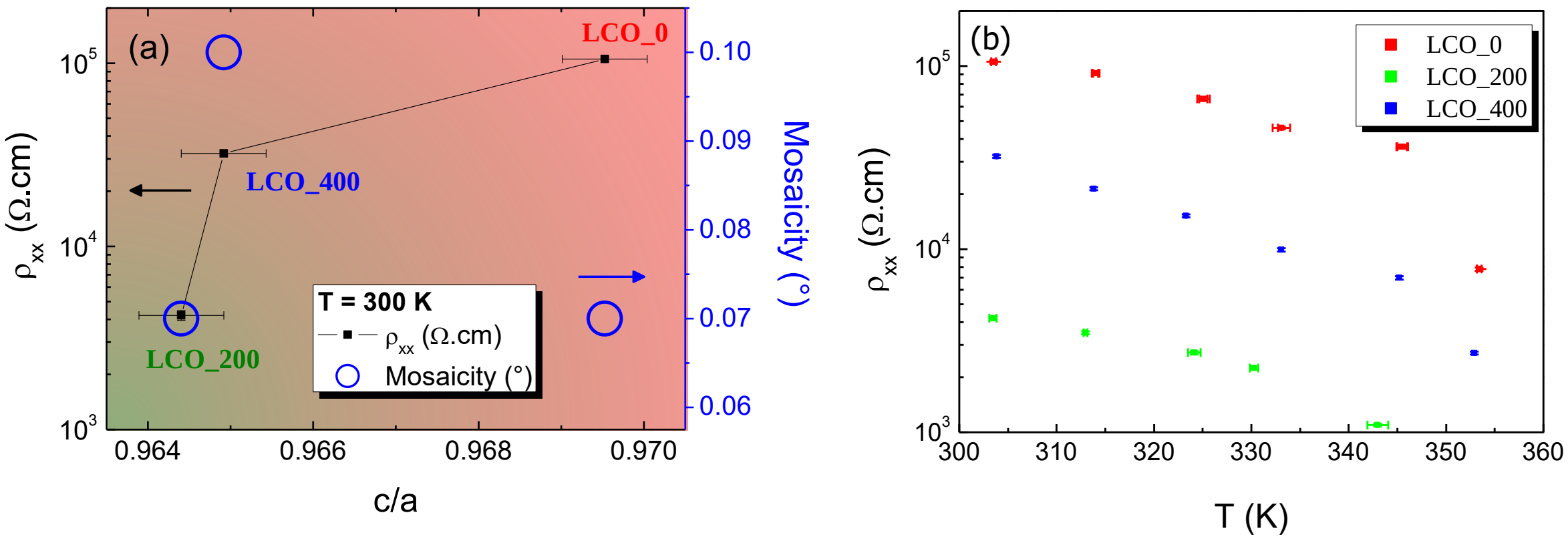

**Fig. 7 Resistivity measurements** of the perovskite samples (LCO_0, LCO_200, LCO_400). (a) In-plane resistivity measured at 300 K and plotted here as a function of oxygen-induced tetragonality (*c/a*), with the mention of the mosaicity. (b) In-plane resistivity as a function of temperature from ~300 to 355 K.

Having established the combined influence of oxygen incorporation and crystalline coherence on the magnetic response, we next examine whether the same structural factors also govern charge transport. Fig. 7(a) shows that plasma assistance markedly reduces the room-temperature resistivity, from ~1 $10^5$ Ω·cm for LCO_0 to ~4 $10^3$ Ω·cm for LCO_200, corresponding to a decrease of approximately 25-fold (more than one order of magnitude). Similarly to magnetic properties, the LCO_400 film presents an intermediate value of resistivity between those of LCO_0 and LCO_200. The comparison between LCO_0 and LCO_200 highlights the dominant role of oxygen incorporation in the overall transport evolution. LCO_0 exhibits both the largest $c_{OOP}$, indicative of stronger vacancy-induced chemical expansion, and the highest resistivity, whereas LCO_200 combines a strongly contracted $c_{OOP}$ with the lowest resistivity. This trend is consistent with oxygen vacancies acting as compensating defects in this self-doped *p*-type cobaltite, reducing the effective hole concentration and increasing the resistivity.[8] However, the comparison between LCO_200 and LCO_400 indicates that oxygen chemistry alone is insufficient to account for the transport behavior. Although both samples exhibit nearly identical $c_{OOP}$ values within the experimental resolution, their room-temperature resistivities differ by nearly one order of magnitude. The 40% larger mosaicity in LCO_400 reflects reduced long-range epitaxial coherence together with a broader distribution of local lattice tilts and low-angle boundaries, which may introduce additional carrier scattering and reduce the effective electronic coherence. Taken together, these two pairwise comparisons indicate that oxygen incorporation primarily governs the average lattice distortion and carrier compensation, whereas crystalline coherence becomes an additional structural parameter once the average lattice distortion is essentially fixed.

The temperature-dependent resistivity measured between ~300 and 350 K (Fig. 7(b)) exhibits thermally activated semiconducting behavior for all perovskite films, consistent with previous reports on LCO and related cobaltite thin films.[2,29–31] Owing to the insulating nature of the present samples, the transport measurements were performed using a home-built high-resistance setup with an upper measurement limit of approximately $10^5$ Ω·cm, as discussed in experimental section. As a result, the accessible temperature range is limited, since the sample resistance exceeds this limit at lower temperatures. Within this relatively narrow temperature window, Mott variable-range hopping (VRH),[29] small-polaron hopping (SPH)[30] and Arrhenius law[31] provide reasonable descriptions of the data, although the SPH representation yields the best linearity (Fig. S7). Therefore, the present measurements do not allow the transport mechanism to be uniquely identified. Consequently, the activation energy (Ea) was estimated from the average values obtained using the Arrhenius and SPH models, providing a representative measure of the thermal activation behavior (Fig. S8). The optimally grown film LCO_200 exhibits the lowest activation energy (Ea = 337 meV), whereas the less conductive samples display larger values (Ea > 400 meV). A plausible microscopic interpretation can be discussed within the bandwidth picture proposed for cobaltite perovskites.[32] Since direct measurements of the Co–O bond lengths and Co–O–Co bond angles (*e.g*., by synchrotron diffraction or extended X-ray absorption fine structure (EXAFS)) were not performed, a bandwidth-driven mechanism cannot be established conclusively. Nevertheless, the present results are consistent with previous studies suggesting that the electronic bandwidth is highly sensitive to the local Co–O–Co geometry.[32] In the present films, oxygen deficiency may both reduce the effective bandwidth through vacancy-induced lattice expansion and decrease the hole concentration through carrier compensation, whereas increased mosaicity may introduce local lattice tilts and crystallographic inhomogeneities that locally modify the Co–O–Co geometry without producing a measurable change in the average lattice parameter. The resulting reduction of the effective Co 3d–O 2p orbital overlap would enhance carrier localization and increase the activation energy for thermally activated (possibly polaronic) hopping.[32,33] This framework provides a plausible explanation for the higher resistivity and activation energy of LCO_400 relative to LCO_200 despite their nearly identical average lattice parameters.

## Carrier density and thermopower

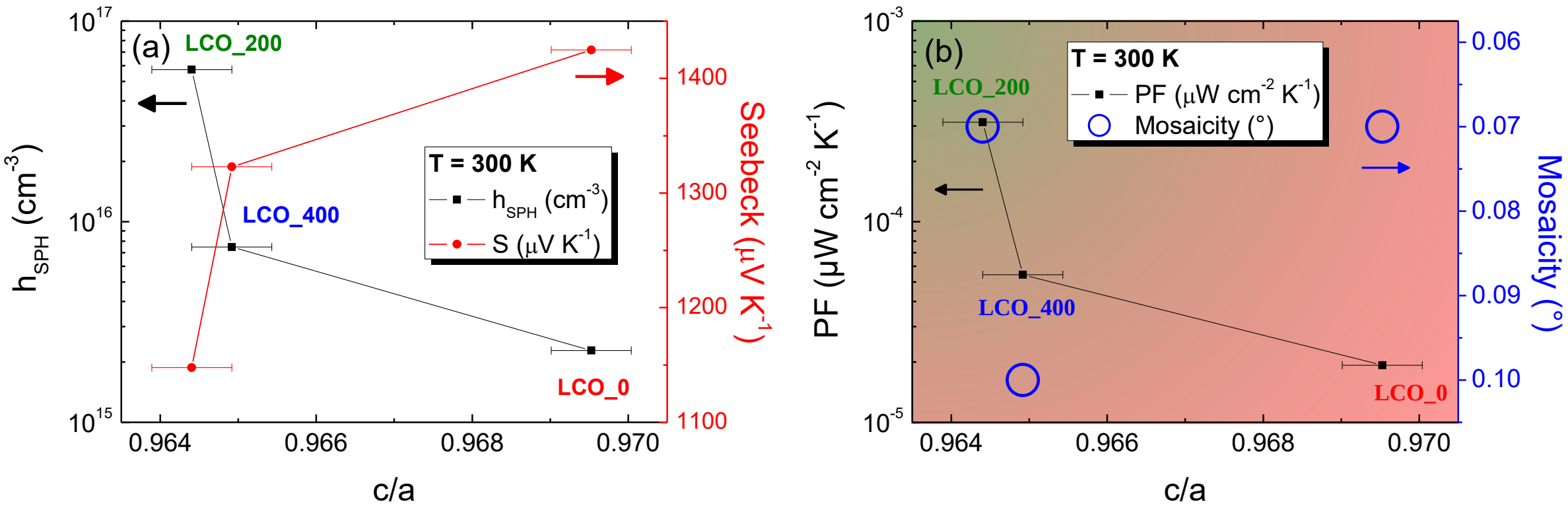

**Fig. 8 Information extracted from SPH model** for the perovskite samples (LCO_0, LCO_200, LCO_400). (a) Effective hole concentration ($h_{SPH}$, left) and Seebeck coefficient (*S*, right) as a function of oxygen-induced tetragonality. (b) Thermoelectric power factor (PF = $S^2/\rho_{xx}$) at 300 K plotted as a function of oxygen-induced tetragonality, with the indication of the mosaicity.

Assuming that holes are the main carriers, with a mobility of 0.026 $cm^2·V^{−1}·s^{−1}$,[32] the effective hole concentration ($h_{SPH}$) was derived from the measured resistivity, and the Seebeck coefficient was then estimated using Heikes’ formula, $S = (k_B/e) \ln[2(1 − c)/c]$, where $k_B$ is the Boltzmann constant, $e$ is the elementary charge and $c$ is the fraction of available hopping sites occupied by polarons (Fig. 8(a) and ESI, Table S2).[34,35] To benchmark this procedure, we applied the same calculation to bulk LCO data from Maignan *et al.*,[18] yielding $S$ = 612 $µV·K^{−1}$, close to the reported experimental value (637 $µV·K^{−1}$, ∼3.9% deviation). Because a fixed mobility is assumed, $h_{SPH}$ should be regarded as an effective quantity that captures the relative evolution across the sample series rather than the absolute carrier density. The effective hole concentration follows the order LCO_200 > LCO_400 > LCO_0, while $S$ evolves in the opposite way (Fig. 8(a)), as expected for a *p*-type system. The lowest $h_{SPH}$, found for LCO_0, is consistent with its largest $c_{OOP}$ and with stronger hole compensation in this oxygen-deficient film. In contrast, LCO_200 and LCO_400 exhibit nearly identical $c_{OOP}$, indicating comparable oxygen incorporation, yet LCO_400 shows a markedly lower $h_{SPH}$. Since $h_{SPH}$ is derived from the resistivity using a fixed mobility, this difference cannot be attributed to carrier compensation alone and more likely reflects a reduced effective mobility, consistent with the additional carrier scattering expected from the larger mosaicity of LCO_400. This comparison further supports the conclusion that oxygen incorporation primarily governs the average lattice state, whereas crystalline coherence provides an additional contribution to the transport properties once the average lattice state becomes essentially unchanged. Based on the measured resistivity and the estimated Seebeck coefficient, the thermoelectric power factor $PF = S^2/\rho_{xx}$ was calculated (Fig. 8(b)). Although $PF$ remains low in our undoped films, it increases by more than one order of magnitude (from $\sim 2 \times 10^{−5}$ to $\sim 3 \times 10^{−4}$ $µW·cm^{−1}·K^{−2}$) with increasing oxygen incorporation (lower $c/a$), consistent with the strong reduction of $\rho_{xx}$. This suggests that much higher $PF$ values should be achievable upon controlled hole doping; for example, ∼8 at.% Sr-doped epitaxial $La_{1−x}Sr_xCoO_3$ reaches $PF \approx 1$ $µW·cm^{−1}·K^{−2}$, about three orders of magnitude higher than our undoped films.[36]

## Conclusions

This work clarifies that oxygen incorporation alone does not fully determine the functional properties of epitaxial LCO. While oxygen incorporation primarily controls the average lattice parameter and the overall evolution of the magnetic and transport properties, it cannot explain the different behaviors observed for films with nearly identical lattice parameters. Instead, the present results demonstrate that microstructural properties such as the crystalline coherence, quantified by the rocking-curve mosaicity, provides an additional structural parameter that remains important once the average lattice state becomes essentially unchanged. This distinction resolves the apparent discrepancy between oxygen chemistry and functional response, and highlights that optimizing epitaxial LCO requires simultaneous control of both oxygen incorporation and crystallographic coherence. We expect this framework to be broadly applicable to other oxygen-sensitive epitaxial perovskite oxides.

## Supplementary Information

The supporting information is available free of charge, including X-ray reflectivity (XRR), X-ray Photoelectron Spectroscopy (XPS), SQUID measurement, in-plane resistivity measurement.

## Author contributions

T.Z. prepared the samples, realized the structural and electrical characterizations, analyzed the data, made the figures and wrote the first draft of the manuscript. B.D. performed the magnetic characterizations, analyzed the corresponding data and wrote the corresponding paragraph. A.C. analyzed the XPS results with T.Z and A.L. R.D. performed the Seebeck measurements and contributed to the resistivity measurements. N.B.B. performed chemical analysis of the films composition by inductively coupled plasma mass spectrometry (ICP-MS). A.L. analyzed the XPS results with T.Z. and A.C. C.B. performed the XPS characterizations with T.Z. C.F. contributed to the film growth and structural characterizations. G.S-G. contributed to the film growth and structural characterizations. S.P. co-supervised the work and contributed to the (thermo)electric characterizations. L.K. supervised the work at Technion. R.B. led and supervised the overall work, and reviewed the original draft. All authors contributed to, and approved, the final version of the manuscript.

## Conflicts of interest

There are no conflicts to declare.

## Data availability

The data are available from the corresponding author upon reasonable request.

## Acknowledgements

We acknowledge the French Ministry of Europe and Foreign Affairs (MEAE) and the French Ministry of Higher Education, Research and Innovation (MESR), as well as the Israel Ministry of Innovation, Science and Technology (contract 1001819135), for the joint financial support from the collaborative Israeli-French PHC Maïmonide research program through the granted project TOP (2025–2026). We also acknowledge the CNRS (Cellule Energie) for the funding of the project PEPS Energie TEOX (2024). We thank Philippe Regreny for technical support on oxide MBE, Aziz Benamrouche for AFM observations, Benjamin Fornacciari for scanning electron microscopy with energy-dispersive X-ray spectroscopy (SEM-EDX) measurements and Bruno Canut for Rutherford backscattering spectrometry (RBS) measurements.

# Interplay of Oxygen Incorporation and Crystalline Coherence in Governing the Magnetic, Electronic and Thermoelectric Properties of Epitaxial $LaCoO_3$ Thin Films

Tongwei Zhu,[a] Brajagopal Das,[b] Amit Cohen,[b] Régis Debord,[c] Nadia Baskali Bouregaa,[d] Anne Lamirand,[a] Claude Botella,[a] Clarisse Furgeaud,[a] Guillaume Saint-Girons,[a] Stéphane Pailhès,[c] Lior Kornblum,[b] and Romain Bachelet[a]*

## Content:

[a.] *Institut des Nanotechnologies de Lyon - INL, UMR5270, CNRS, Université Claude Bernard Lyon 1, INSA, CPE Lyon, Ecole Centrale de Lyon, 69134 Ecully, France. *E-mail : romain.bachelet@ec-lyon.fr*

[b.] *Andrew and Erna Viterbi Faculty of Electrical and Computer Engineering, Technion Israel Institute of Technology, Haifa 32000-03, Israel.*

[c.] *Institut Lumière Matière – ILM, UMR5306, CNRS, Université Claude Bernard Lyon 1, 69622 Villeurbanne, France.*

[d.] *Institut des Sciences Analytiques – ISA, UMR5280, CNRS, Université Claude Bernard Lyon 1, 69100 Villeurbanne, France.*

# Supplementary Material

## I. X-Ray Reflectivity (XRR)

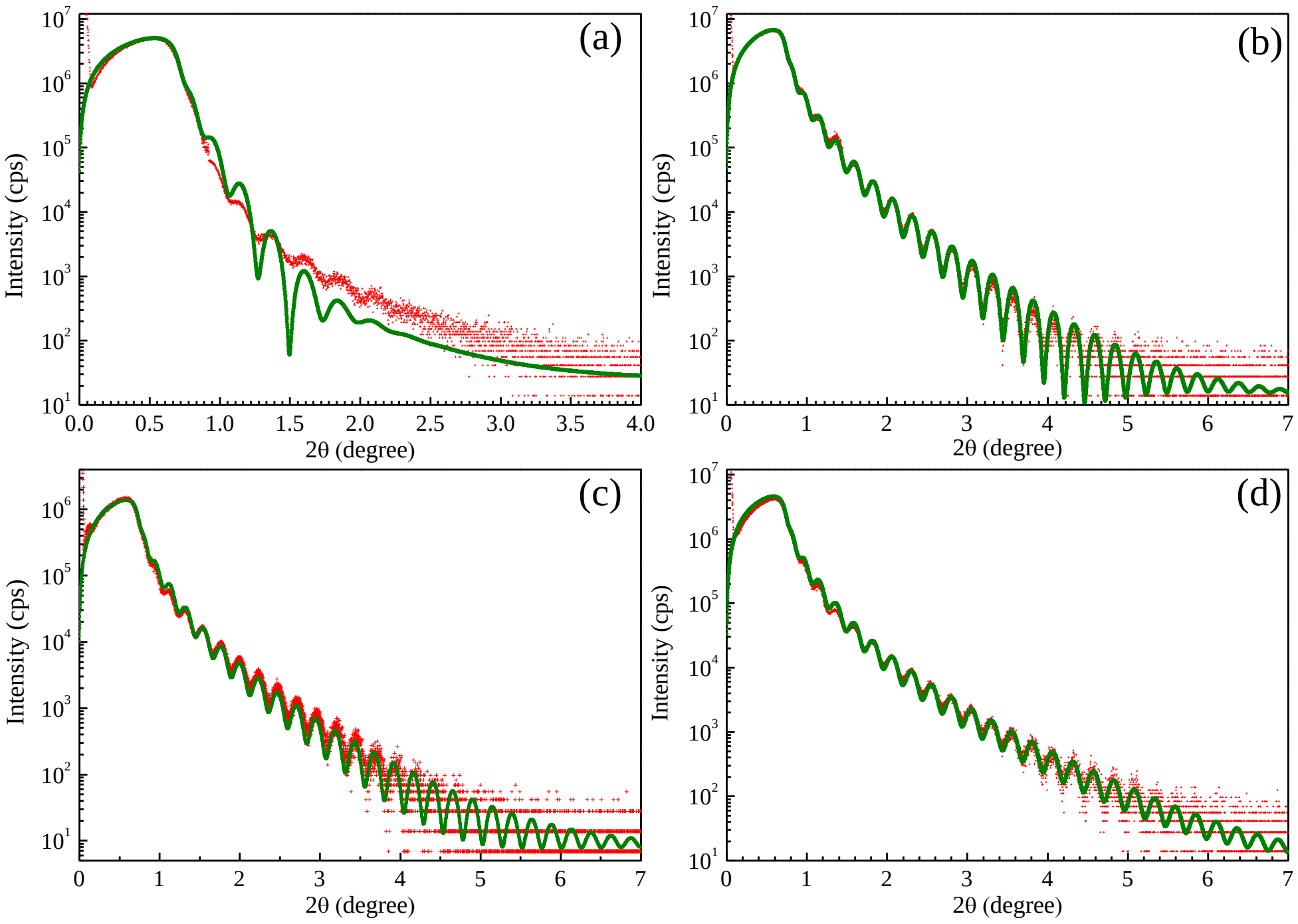

**Fig. S1** XRR spectra, including the experimental raw data (red dots) and the fitting results (green lines) of all samples. (a) LCO_poly, (b) LCO_0, (c) LCO_200 and (d) LCO_400.

In Fig. S1, the experimental X-ray reflectivity (XRR) data of all perovskite (PV) samples were well reproduced by the fitting curves, which captures both the interference fringe periodicity and the overall decay. Poorer fitting quality in Fig. S1 (a) can be caused by composition variation across the film, since it is not a PV phase. The extracted values indicate a film thickness of ~ 30 nm and RMS surface roughness of 2.2 nm, 0.56 nm, 0.43 nm, and 0.34 nm for LCO_poly, LCO_0, LCO_200, and LCO_400, respectively. The RMS surface roughness measured by atomic force microscopy (AFM) and by XRR are compared in Fig. S2. Although reflectometry RMS showed slightly higher value, a consistent trend can be observed and similar values, as shown in Fig. S2.

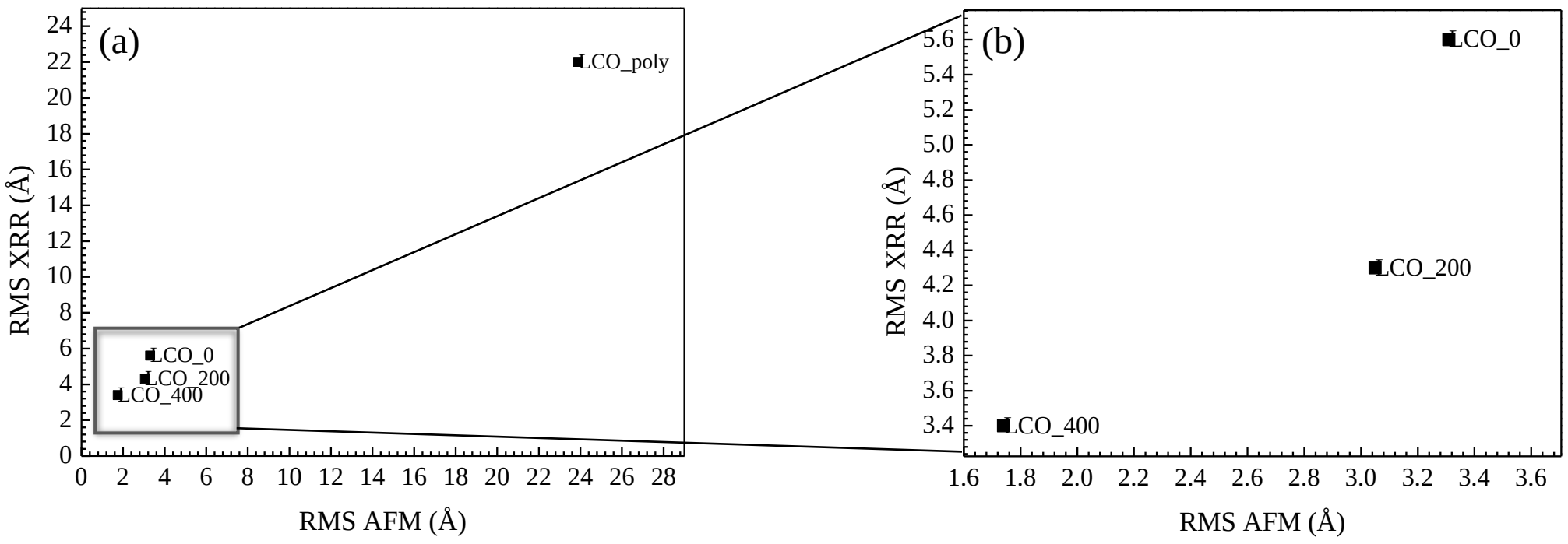

**Fig. S2** RMS comparison of XRR and AFM. (a) All samples’ roughness, (b) Zoom for all PV samples.

## II. X-ray Photoelectron Spectra (XPS)

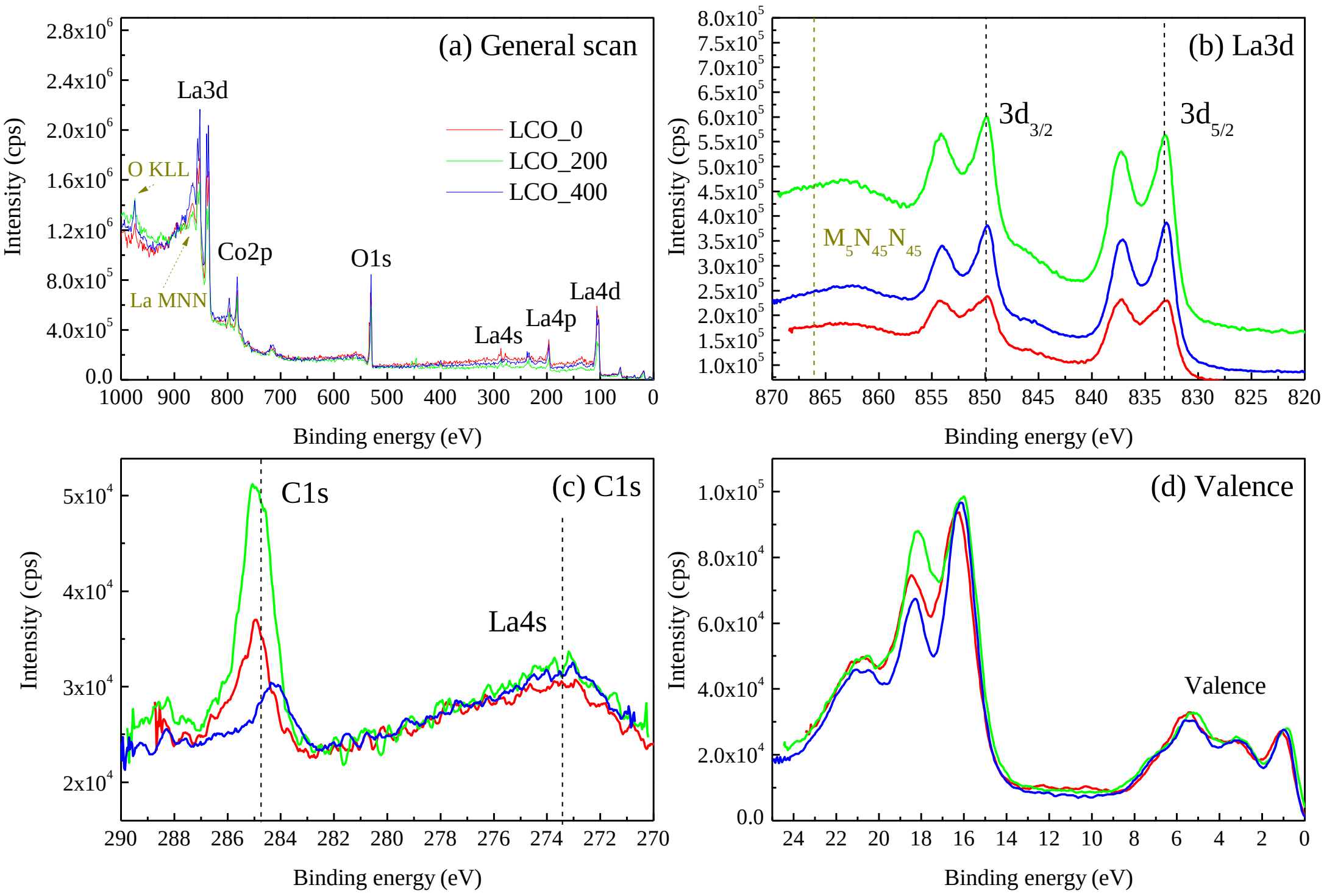

**Fig. S3** XPS spectra for all PV samples: LCO_0 (red), LCO_200 (green) and LCO_400 (blue). (a) General scan, (b) La3d core level, (c) C1s core level, and (d) Valence band.

Fig. S3 presents complementary XPS results to Fig. 5 with (a) general scan, (b) La3d core level, (c) C1s core level, and (d) valence band. Since the O1s core level (CL) signal arises from multiple oxygen species—including lattice oxygen, surface oxygen, and adsorbed components—a deconvolution of the O1s peak was performed to isolate the lattice oxygen contribution, using reference core-level binding energies reported in the literature,[1,2] as shown in Table S1.

**Table S1.** CLBEs of different oxygen related species reported in literature. The subpeak color in Fig. S4 is listed below.

| Peak | CLBE (eV) | Subpeak color | Ref |
| --- | --- | --- | --- |
| Surface oxidic oxygen (polar compensation/reconstruction) | 531.50 | Cyan | Stoerzinger et al.[1] |
| Lattice oxygen | 528.72 | Magenta | Stoerzinger et al.[1] |
| Adsorbed oxygen on Co site (O*–Co) | 528.17 | Orange | Whitten et al.[2] |
| Surface oxygen coordinated to Co (O–Co) | 529.32 | Dark yellow | Whitten et al.[2] |
| Surface hydroxyl (OH) | 530.50 | Navy | Stoerzinger et al.[1] |
| Adsorbed $H_2O$ | 532.75 | Purple | Whitten et al.[2] |
| $CO_2$ bidentate—surface-adjacent O | 530.89 | Wine | Whitten et al.[2] |
| $CO_2$ bidentate—vacuum-pointing O | 530.60 | Olive | Whitten et al.[2] |
| $CO_2$ monodentate—both O’s near surface (average) | 530.17 | Dark cyan | Whitten et al.[2] |
| Surface (bi)carbonate ($CO_3$) | 531.30 | Royal | Stoerzinger et al.[1] |

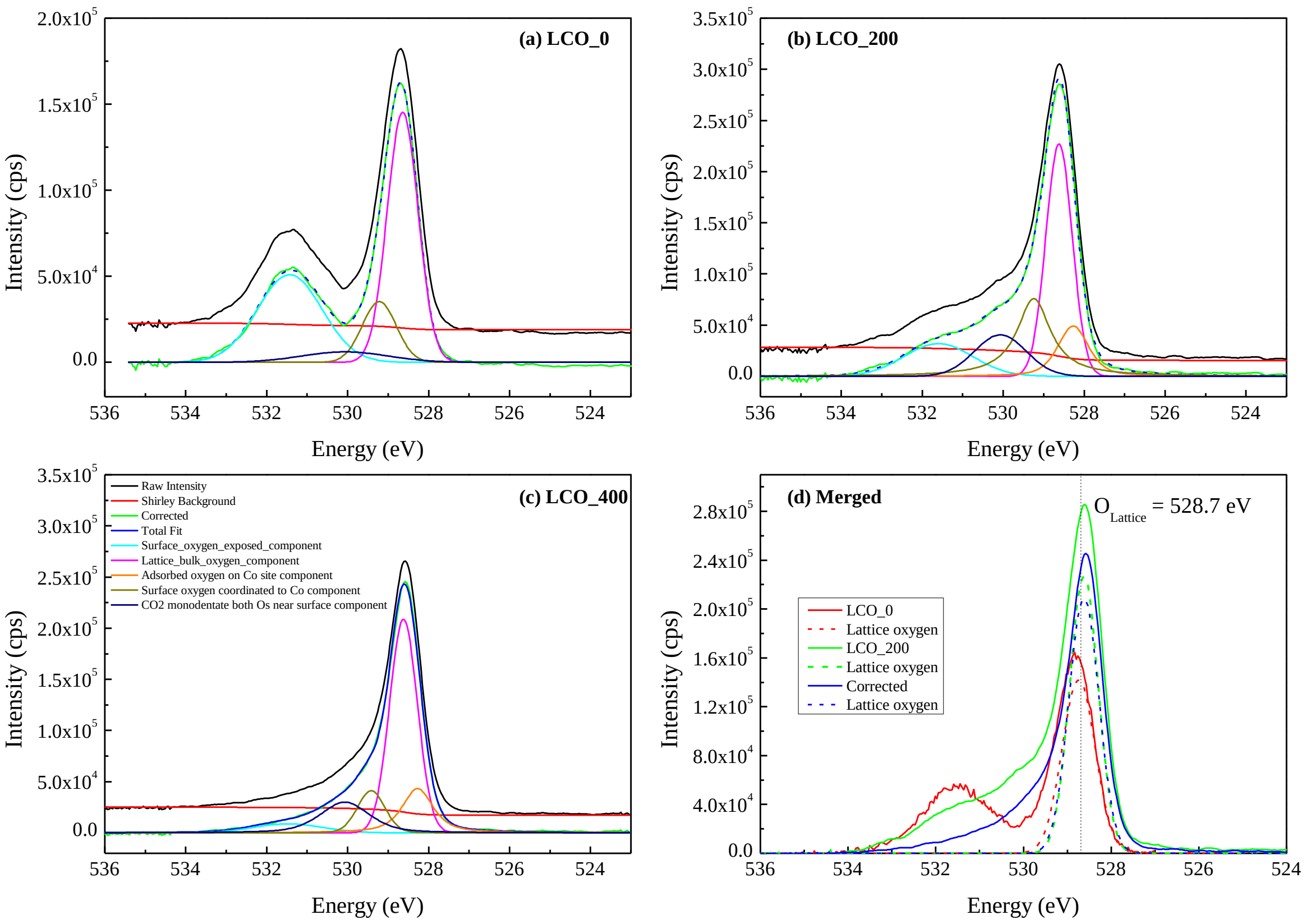

**Fig. S4** Fitting of the O1s core level XPS spectra for the PV samples. (a) LCO_0, (b) LCO_200, (c) LCO_400, The raw data was presented in short black dash. The red line represents Shirley background. The green line represents Shirley background corrected intensity. (d) Overlapped O1s spectra and the lattice oxygen component.

Fig. S4 represents the fitting results of O 1s spectra for LCO_0 (a), LCO_200 (b), and LCO_400 (c). Each spectrum was deconvoluted into pseudo-Voigt subpeaks, with the corresponding binding energies determined from references summarized in Table S1. Beginning with all sub peaks listed in Table S1, a simplification was done to represent current data with only 5 components. It can be seen that the main peak of O1s is mainly due to the lattice oxygen, which is consistent as reported elsewhere.[1,2] Fig. S4(d) provides an overlap of 3 samples with lattice oxygen component. A trend can be observed that the oxygen incorporation has following ordering: LCO_200 > LCO_400 > LCO_0. However, as mentioned in main text, although this trend exists in current data, it may not be sufficient to prove that the bulk oxygen quantity has this trend due to high sensitivity to surface, difference in crystallinity, roughness, surface contamination etc. This oxygen trend is more correctly revealed in systematic study of magnetic and transport responses.

## III. Magnetic Measurement (by SQUID Magnetometer)

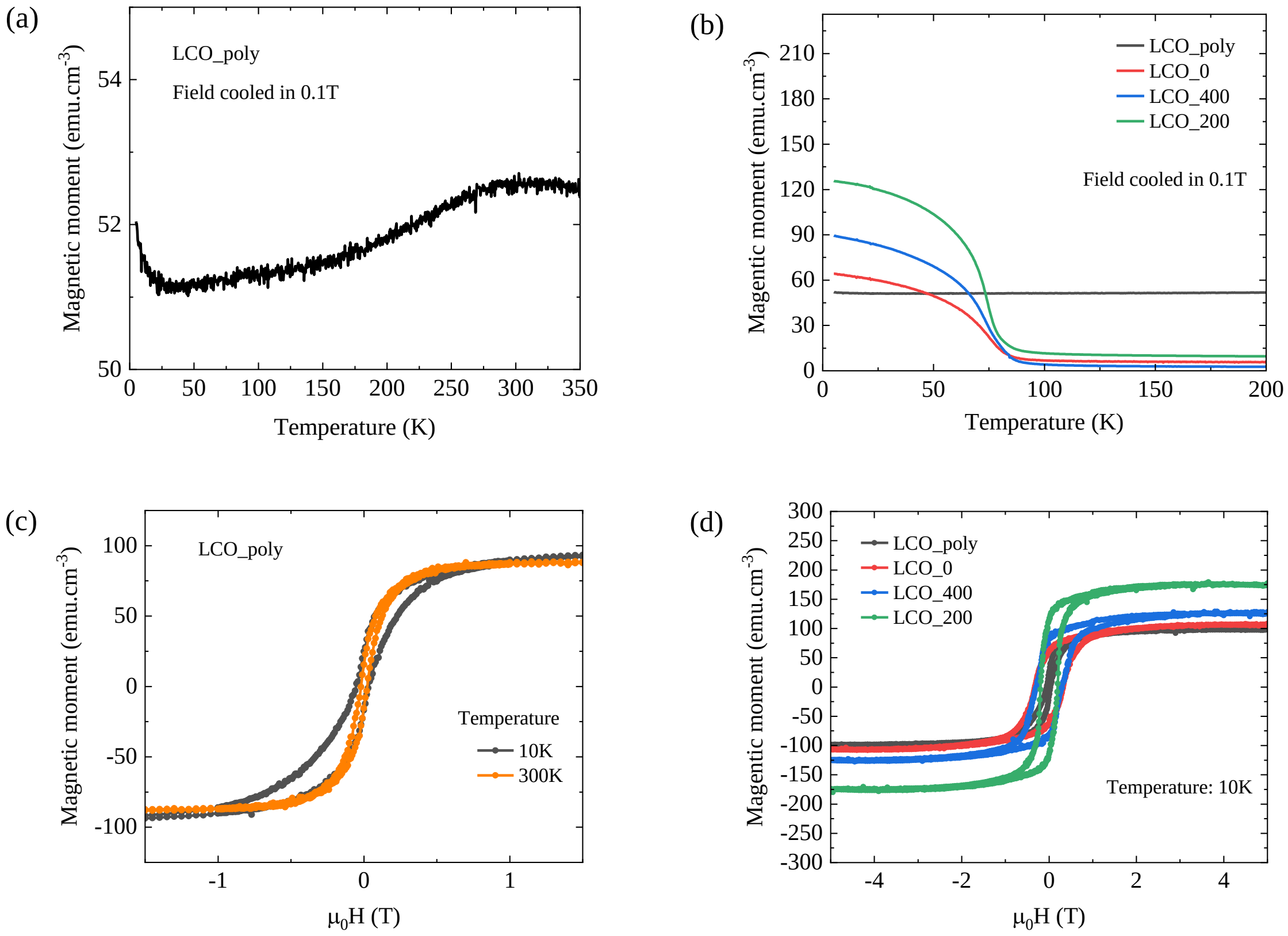

**Fig S5**. Magnetic characterization of the polycrystalline film and comparison with the epitaxial LCO films. (a) Temperature-dependent magnetization (M–T) of the polycrystalline film alone and (b) M–T of all films. (c) Magnetic-field-dependent magnetization (M–H) of the polycrystalline film alone at 10K and 300K and (d) M–H of all films at 10K. For the M–T measurements, the samples were field-cooled in 0.1 T, and the data were collected during warming. For the M–H loops at 10K, the samples were zero-field-cooled to 10 K, after which the hysteresis loops were measured by sweeping the magnetic field from +5 T to –5 T and back to +5 T. In all measurements, the magnetic field was applied parallel to the film plane. To compare the magnetic behavior of the polycrystalline film with the epitaxial LCO films, the magnetization values are calculated per unit volume.

The magnetic characterization of the polycrystalline film (Fig. S5 (a) reveals clear differences compared to the epitaxial LCO films (Fig. S5 (b)). The M–T curve shows no distinct paramagnetic-to-ferromagnetic transition near 85 K, which is a hallmark of epitaxial LCO as mentioned in main text. Instead, the polycrystalline film exhibits ferromagnetism across a broad temperature range, as confirmed by the M–H loops (Fig. S5 (c)). However, its saturation magnetization is nearly half that of the LCO_200 film (Fig. S5 (d)). The persistence of ferromagnetism up to room temperature and beyond suggests that a metallic Co phase is likely dominant in the polycrystalline film.[3] In addition, a subtle downturn in the M–T curve below ~290 K indicates a possible contribution from an antiferromagnetic cobalt oxide phase.[4] However, further studies are required to determine the precise composition of the polycrystalline film responsible for its ferromagnetic behavior.

## IV. In Plane (IP) Resistivity Measurement

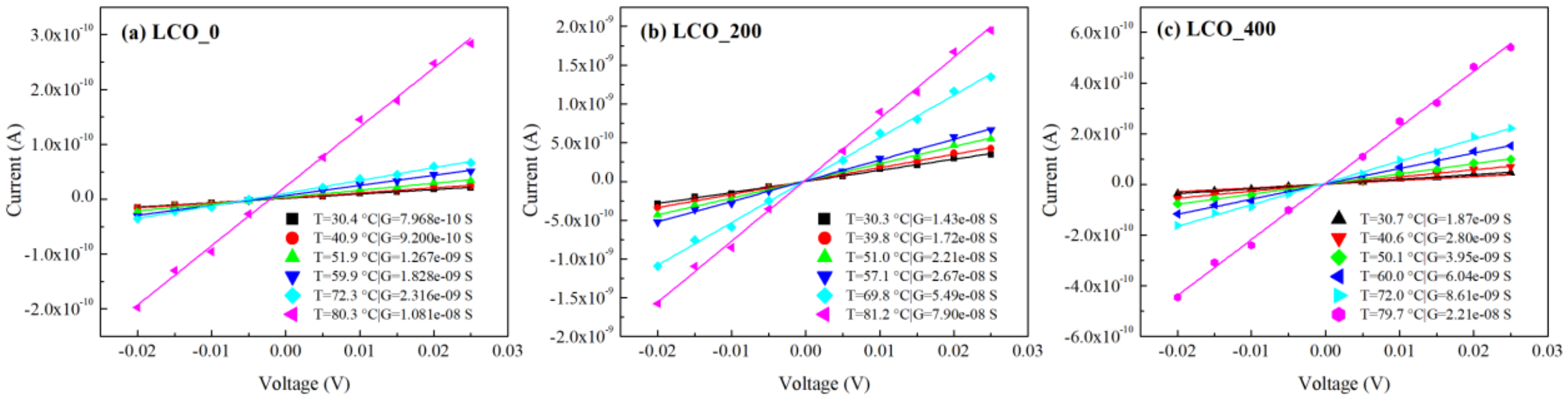

**Fig S6**. I-V curve and linear fitting for temperature dependent measurement. Temperature and deduced conductance (S) are listed in legend.

To understand transport mechanism of charge carriers in LCO, temperature-dependent resistivity measurements were carried out from ~300 to 350 K. Fig. S6 shows the I-V curve for temperature dependent resistivity measurement. High-quality linear fitting confirmed that the contact between electrodes and film is ohmic. A general decreasing trend was observed, suggesting a semiconductor (SC) behavior. To understand the transport mechanism behind, the ρ-T curve was then fitted by 3 models: Arrhenius law (row 1), Small Polaron Hopping (SPH) (row 2) and Variable Range Hopping (VRH) (row 3), as shown in Fig. S7. Activation energy (Ea) was then extracted based on each model. It can be seen that both SPH and Arrhenius law showed good fitting results, where SPH is slightly better than Arrhenius law.

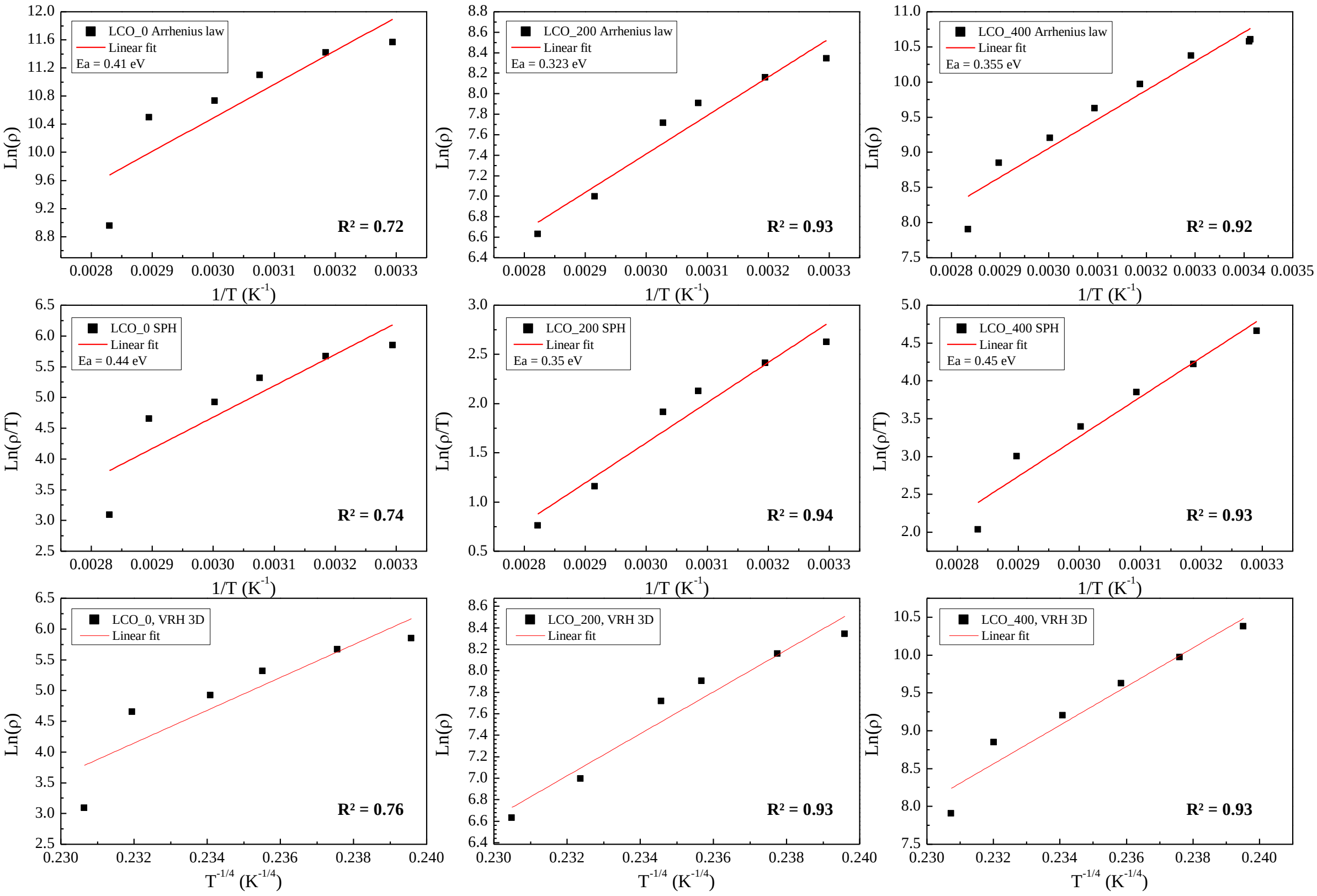

**Fig. S7** Temperature dependent fitting by 3 models: Arrhenius law, SPH and VRH 3D.

The trend of Ea is presented in Fig. S8 by extracting from SPH and Arrhenius law. A general decreasing trend of Ea with increase of oxygen content is observed in Fig. S8. For SPH, $Ea=\Delta H_m + Eg/2$ where ΔHm is hopping enthalpy and Eg is carrier excitation energy.[5] Oxygen vacancies can disrupt or weaken the Co–O–Co hopping pathways, thereby increasing the local potential barrier for polaron hopping and leading to a larger hopping enthalpy $\Delta H_m$.

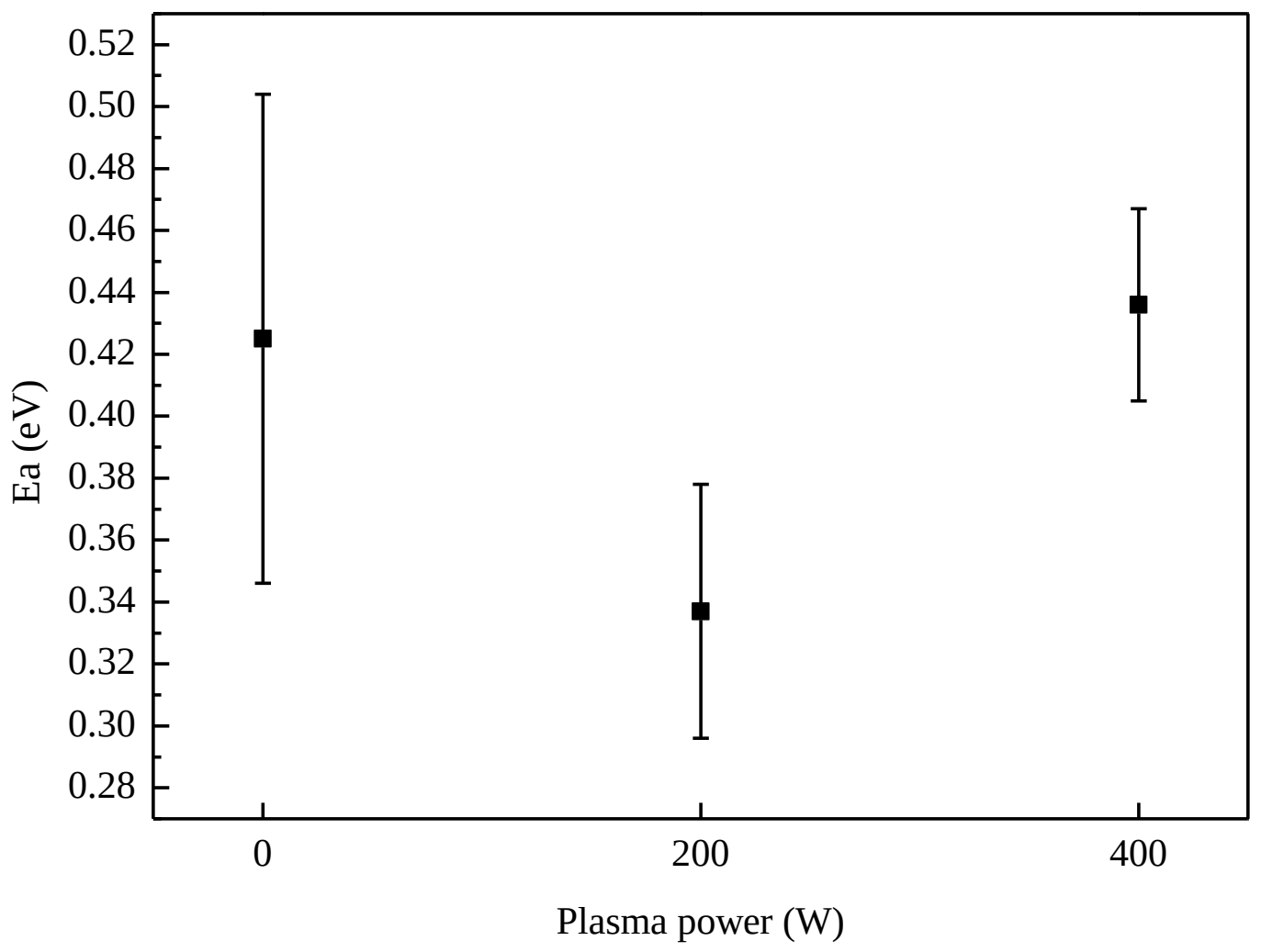

**Fig. S8** Activation energy as a function of plasma power. The black points are extracted from Arrhenius law and the reds are extracted from SPH model.

Due to the low temperature range as described in experimental section, Ea can not be determined by a specific model. It is thus estimated by averaging SPH and Arrhenius law. The Arrhenius law is shown in Eq. 1:

$$R_s = R_{s,0}e^{E_{a1}/k_BT} \qquad \text{Eq. 1}$$

Where R0 is a pre-exponential factor, (Ea1) is the activation energy determined by Arrhenius law, and (kB) is the Boltzmann constant. Similarly, the SPH model is shown in Eq. 2.

$$R_s = R_{s,0}Te^{E_{a2}/k_BT} \qquad \text{Eq. 2}$$

Where Rs,0 is pre-exponential factor, Ea2 is activation energy determined by SPH and kB is the Boltzmann constant and T is the measuring temperature. As shown in Fig. S8, Ea is an average of 2 models and the error bar was determined by Eq. 3 to correctly calculate error propagation.

$$\mathrm{E}_{\text{a,err}} = \sqrt{(\frac{\mathrm{E_{a1}}-\mathrm{E_{a2}}}{2})^2 + (\frac{1}{2}\sqrt{\mathrm{E}_{\text{a1,err}}^2 + \mathrm{E}_{\text{a2,err}}^2})^2} \quad \text{Eq. 3}$$

Where Ea,err is the error bar shown in Fig. S8, Ea1 and Ea2 are Ea determined from 2 models as described previously and Ea1, err and Ea2, err are errors on Ea for Arrhenius law and SPH model, respectively.

## V. Estimation of Carrier Information and Thermoelectric Properties Based on SPH Model

In this section, calculations were made based on the assumption that only holes are mobile. Electrons are trapped[5] and ionic conduction by oxygen vacancies is ~$10^5$ times smaller than electronic conduction[6] for δ ranging from 0 to 0.04. Based on Heikes formula, one can extract Seebeck coefficient by Eq. (4) where $k_B$ is Boltzmann constant, e is electronic charge and $c_{SPH}$ is fraction of sites occupied by polarons.

$$S = \frac{k_B}{e} \ln[\frac{2(1-c_{SPH})}{c_{SPH}}] \qquad \text{Eq. 4}$$

The concentration of polarons ($h_{SPH}$) participated in the conduction can be estimated by Eq. 5, where ρ is IP resistivity, e is unit charge and µ is charge carriers mobility which is referred to 0.026 $cm^2.V^{-1}.s^{-1}$ based on literature data.[7]

$$h_{SPH} = \frac{1}{\rho e \mu} \qquad \text{Eq. 5}$$

As $c_{SPH}$ is defined to be the ratio of sites participated to hopping on available sites. It is necessary to calculate available hopping sites per $cm^3$, which is equal to Co sites per $cm^3$ here. Since only 1 Co is present in each unit cell, $N_{Co} = \frac{1}{a^2 \times c_{OOP}}$. Finally, $c_{SPH}$ can be calculated by $h_{SPH}/N_{Co}$. The obtained value is resumed in Table S2.

To evaluate the uncertainty of the Seebeck coefficient estimation made by SPH model, we have chosen the literature reference in which both resistivity ($\rho_{300K}$ = 8.14 Ω.cm) and Seebeck coefficient ($S_{300K}$ = 637 µV/K) are reported, in bulk polycrystal LCO.[8] With our method introduced before, we estimated with those experimental data a $S_{300K}$ = 612 µV/K which means only 3.9 % of error, confirming high reliability of our estimation procedure. The presence of higher oxygen vacancy concentration will compensate holes and decrease charge carrier concentration, which by consequence increase resistivity and Seebeck coefficient.

**Table S2**: Information deduced based on SPH model. Based on RSM results, IP lattice parameters are equal to 3.905 Å (STO). The calculation is done at 300 K. A reference was added for fully oxidized bulk LCO (Since the sample was heated at 1250 °C in air, we assume that the oxygen vacancy is nearly 0).[8]

| Sample name | a = b (Å) | c (Å) | $N_{Co}$ ($cm^{-3}$) | $h_{SPH}$ ($cm^{-3}$) | $c_{SPH}$ | ρ (Ω.cm) | Seebeck (µV/K) | PF ($µW.cm^{-1}.K^{-2}$) |
| --- | --- | --- | --- | --- | --- | --- | --- | --- |
| Maignan et al.[8] | 5.443 | 13.051 | $1.79 \times 10^{22}$ | $2.95 \times 10^{19}$ | $1.65 \times 10^{-3}$ | 8.14 | 612 (Calculated)<br>637 (Measured) | $4.61 \times 10^{-2}$ |
| LCO_0 | 3.905 | 3.786 | $1.73 \times 10^{22}$ | $2.28 \times 10^{15}$ | $1.32 \times 10^{-7}$ | $1.05 \times 10^{5}$ | 1424 | $1.93 \times 10^{-5}$ |
| LCO_200 | 3.905 | 3.766 | $1.74 \times 10^{22}$ | $5.72 \times 10^{16}$ | $3.29 \times 10^{-6}$ | $4.2 \times 10^{3}$ | 1147 | $3.13 \times 10^{-4}$ |
| LCO_400 | 3.905 | 3.768 | $1.74 \times 10^{22}$ | $7.48 \times 10^{15}$ | $4.30 \times 10^{-7}$ | $3.2 \times 10^{4}$ | 1322 | $5.45 \times 10^{-5}$ |

## Supplementary References